\documentclass[aip,amsmath,amssymb]{revtex4-1}
\usepackage{graphicx}
\everymath{\displaystyle}

\begin{document}
\title{Molecular Dynamics Study of Rayleigh--Taylor Instability at Liquid-Liquid Interfaces}

\author{Yuki Ito and Hiroshi Watanabe\thanks{hwatanabe@appi.keio.ac.jp}}
\affiliation{
    Department of Applied Physics and Physico-Informatics, Faculty of Science and Technology, Keio University, Kanagawa 233-8522, Japan
}

\begin{abstract}
    We investigate Rayleigh--Taylor instability at a liquid--liquid interface using molecular dynamics simulations. Oppositely directed forces drive two immiscible fluids of equal density. By imposing a single-mode sinusoidal perturbation on the initial interface, we suppress the relative influence of thermal fluctuations and accurately measure the growth and decay rates of individual modes, including stable modes. This approach enables us to determine the dispersion relation over a wide range of wavenumbers, including the stable regime. The resulting dispersion relation is well described by the functional form predicted by continuum linear stability theory. From the critical wavenumber and the slope of the dispersion relation near it, we estimate the interfacial tension and shear viscosity. However, these estimates differ significantly from the values independently obtained from equilibrium simulations.
\end{abstract}

\maketitle

\section{Introduction}

The growth of Rayleigh--Taylor (RT) instability and the evolution of interfacial structures have been extensively studied through linear stability analysis and numerical simulations based on the Navier--Stokes (NS) equations, which treat fluids as continua~\cite{chandrasekhar1961,mikaelian1996}. Although thermal fluctuations are neglected in conventional deterministic continuum descriptions, a stochastic lubrication equation incorporating thermal fluctuations has been proposed and shown to reproduce the shapes observed in molecular dynamics (MD) simulations of nanojet breakup~\cite{moseler2000}. Thermal fluctuations have also been reported to significantly affect the growth and morphology of interfacial instabilities at microscopic scales~\cite{zhao2019,barker2023}. However, it remains unclear whether deviations from continuum theory observed at microscopic scales originate from thermal fluctuations or from the discrete nature of the atoms constituting the fluid. Since both effects become relevant at microscopic scales, distinguishing their contributions requires examining the time evolution of interfaces at the atomic level and comparing the results with continuum theory.

Molecular dynamics (MD) simulations, which directly track the motion of individual atoms, provide a useful approach for such comparisons. MD simulations allow the time evolution of interfaces to be examined while accounting for both thermal fluctuations and atomic discreteness. Large-scale MD simulations have reproduced RT instability and revealed the growth of interfacial perturbations initiated by thermal fluctuations and the subsequent mixing process~\cite{kadau2004}. Further studies demonstrated the important role of thermal fluctuations in the mixing process associated with RT instability and reported that macroscopic flow phenomena reproduced by atomistic simulations exhibit behavior consistent with continuum theory~\cite{kadau2007,kadau2008}. However, MD simulations are computationally expensive compared with continuum simulations, making it difficult to accurately measure the growth rates of individual modes. The dispersion relation of RT instability has been determined by performing numerous large-scale MD simulations and applying Fourier analysis to spontaneously growing fluctuations at an initially flat interface~\cite{Barber2008}. Although the ensemble-averaged growth rates were generally consistent with predictions from linear stability analysis, the measured values exhibited considerable scatter at high wavenumbers, making it particularly difficult to accurately characterize the behavior of stable modes. These limitations made it difficult to determine whether deviations from the theoretical predictions arose from thermal fluctuations or reflected a breakdown of the continuum approximation due to atomic discreteness.

One approach to addressing this issue is to control the initial shape of the interface and directly examine the time evolution of specific modes. MD simulations with an initially sinusoidal interface have been performed to investigate the effect of the initial perturbation amplitude on the growth rate of RT instability~\cite{ding2021}. These simulations showed that nonlinear effects become significant as the perturbation amplitude increases, leading to deviations from linear theory. The relationship between these deviations and interfacial tension was also examined, revealing that the deviations observed during the early growth stage in small systems were not attributable to interfacial tension. Furthermore, the influence of mode coupling on interfacial evolution was investigated by simultaneously imposing perturbations with two different wavenumbers. These findings demonstrate that appropriately chosen initial conditions enable a detailed analysis of individual physical effects governing the growth of interfacial instabilities at microscopic scales.

A similar approach was employed by Kikuchi et al.\ to investigate the relationship between thermal fluctuations and deviations from continuum theory in Rayleigh--Plateau instability, another type of interfacial instability, by imposing a single-mode perturbation on the initial interface~\cite{kikuchi2026}. Unlike approaches that analyze spontaneously arising fluctuations at an initially flat interface, this method allows the time evolution of a prescribed mode to be accurately tracked by setting its initial amplitude sufficiently larger than thermal fluctuations. They showed that, even in extremely small systems, the measured growth rates agree well with the predictions of continuum theory when the relative influence of thermal fluctuations is sufficiently small. These results suggest that atomic discreteness alone does not necessarily lead to a breakdown of continuum theory and that thermal fluctuations play an important role in the deviations from theoretical predictions observed at microscopic scales. Furthermore, this method allows the decay of stable modes to be measured directly, enabling accurate determination of the dispersion relation in the high-wavenumber regime, where the signals are easily obscured by thermal fluctuations. However, because each simulation provides information for only a single wavenumber, this approach is computationally more expensive than Fourier analysis of spontaneous fluctuations at an initially flat interface.

In this study, we apply the method of Kikuchi et al.\ to RT instability and determine the dispersion relation over a wide range of wavenumbers, including the stable regime, using large-scale MD simulations. By controlling the initial perturbation to reduce the relative influence of thermal fluctuations, we examine the applicability of continuum theory at microscopic scales. Furthermore, we estimate the interfacial tension and shear viscosity from the critical wavenumber and the slope of the dispersion relation near it. By comparing these estimates with values independently measured in equilibrium MD simulations, we investigate whether equilibrium material properties can be applied to unsteady interfacial dynamics.

The rest of the paper is organized as follows. Section~\ref{sec:method} describes the simulation model and analysis methods. The results are presented in Sec.~\ref{sec:results}. Finally, Sec.~\ref{sec:summary} provides a summary and discussion of the results.

\section{Method} \label{sec:method}

\subsection{Linear Stability Theory}

We consider two semi-infinite layers of incompressible Newtonian fluids, each with a uniform mass density. The upper and lower layers are denoted as fluids 1 and 2, respectively, and both are subject to a uniform downward gravitational acceleration \(g>0\). Imposing continuity of velocity and tangential stress at the interface, the wavenumber \(k>0\) and complex growth rate \(n\) of a small perturbation proportional to \(\exp(ikx+nt)\) satisfy the following dispersion relation,
\begin{equation}
    \label{eq:dispersion}
    \begin{aligned}
        - \left\{ \frac{gk}{n^2} \left[ (\alpha_2 - \alpha_1)  + \frac{k^2\gamma}{g(\rho_1 + \rho_2)}\right] +1 \right\} (\alpha_1 q_2 & + \alpha_2 q_1 -k) -4k\alpha_1\alpha_2                                        \\
        + \frac{4k^2}{n}(\alpha_2 \nu_2 - \alpha_1                                                                                     & \nu_1) \left\{ (\alpha_1 q_2 - \alpha_2 q_1) + k(\alpha_2 - \alpha_1)\right\} \\
        +                                                                                                                              & \frac{4k^3}{n^2}(\alpha_2 \nu_2 - \alpha_1 \nu_1)^2(q_1-k)(q_2-k) = 0,
    \end{aligned}
\end{equation}
where
\begin{equation}
    \alpha_i = \frac{\rho_i}{\rho_1 + \rho_2},\, q_i = \sqrt{k^2 + \frac{n}{\nu_i}}  \quad (i = 1,2).
\end{equation}
Here, \(\rho_i\) and \(\nu_i>0\) denote the mass density and kinematic viscosity of each fluid, respectively, and \(\gamma>0\) is the interfacial tension. The branch of the square root is chosen such that \(\operatorname{Re}q_i>0\), ensuring that the perturbation decays away from the interface. The growth rate \(n\) is generally complex, and its real part determines whether the perturbation grows or decays.

Multiplying the left-hand side of Eq.~\eqref{eq:dispersion} by \(n\) and taking the limit \(n\to0\), the finite critical wavenumber \(k_c>0\) satisfies
\begin{equation}
    (\alpha_2 - \alpha_1) + \frac{k^2\gamma}{g(\rho_1 + \rho_2)}=0.
\end{equation}
Thus, for \(\rho_1>\rho_2\), the critical wavenumber is given by
\begin{equation}
    k_c = \sqrt{\frac{(\rho_1 - \rho_2)g}{\gamma}}.
\end{equation}

For equal kinematic viscosities, \(\nu_1=\nu_2=\nu\), expanding the dispersion relation near the critical wavenumber along the branch for which \(n=0\) at \(k=k_c\) yields
\begin{equation}
    n=-\frac{\gamma}{\nu(\rho_1+\rho_2)}(k-k_c)+O((k-k_c)^2).
    \label{eq:critical-slope}
\end{equation}
This relation shows that the slope of the dispersion relation near the critical wavenumber is determined by the interfacial tension and viscosity. Details of the derivation are provided in Appendix~\ref{sec:critical-slope}.

In the numerical simulations performed in this study, unlike conventional RT instability under a uniform gravitational field, two fluids with equal number and mass densities are arranged in upper and lower layers. An external force of magnitude \(F>0\) is applied downward to each atom in the upper layer and upward to each atom in the lower layer. For this system, the corresponding linear dispersion relation is obtained by replacing the gravitational driving term in conventional RT instability,
\[
    \frac{g(\rho_1-\rho_2)}{\rho_1+\rho_2},
\]
with the equivalent driving acceleration \(F/m\) due to the external forces. This treatment is analogous to the Boussinesq approximation, in which density differences are retained only in the buoyancy term, while a common density is used in the inertial terms~\cite{Lee2012,Gebhard2022}. By identifying the external driving acceleration with the gravitational driving term, we can introduce an effective Atwood number \(\tilde{A}_t\) through \(g\tilde{A}_t=F/m\), where \(g>0\) is a fixed reference acceleration (see Appendix~\ref{sec:effective-atwood}).

Assuming equal kinematic viscosities \(\nu\) in both fluids, Eq.~\eqref{eq:dispersion} reduces, for \(n\ne0\), to
\begin{equation}
    n^2+\nu kn(q+k)=\frac{F}{m}k-\frac{\gamma}{2m\rho}k^3,
    \qquad q=\sqrt{k^2+\frac{n}{\nu}}
    \label{eq:simulation-dispersion}
\end{equation}
which also admits the limit \(n\to0\). The critical wavenumber and the slope of the dispersion relation near it are therefore given by
\begin{equation}
    k_c=\sqrt{\frac{2\rho F}{\gamma}},\qquad
    \left.\frac{dn}{dk}\right|_{k_c}=-\frac{\gamma}{2\mu},
    \qquad \mu=m\rho\nu.
\end{equation}
Here, \(\mu\) is the dynamic viscosity of each fluid. Thus, the interfacial tension and dynamic viscosity can be determined from the critical wavenumber \(k_c\) and the slope \(s=(dn/dk)_{k_c}\) of the dispersion relation obtained from MD simulations as \(\gamma=2\rho F/k_c^2\) and \(\mu=-\gamma/(2s)\), respectively. This approach enables a comparison between the material properties inferred from unsteady interfacial dynamics and those independently measured under equilibrium conditions.

\subsection{Numerical Simulations}

\subsubsection{Molecular Dynamics Simulations}

In this study, we model two immiscible fluids using particles of types A and B with identical masses and like-particle interactions, while assigning a different interaction to unlike particles. For like-particle pairs (A--A and B--B), we use the Lennard--Jones (LJ) potential, which includes an attractive interaction,
\begin{equation}
    \phi_{\mathrm{LJ}}(r)=4\varepsilon
    \left[\left(\frac{\sigma}{r}\right)^{12}
        -\left(\frac{\sigma}{r}\right)^6\right],
    \label{eq:lj}
\end{equation}
where \(r\) is the interparticle distance, and \(\sigma\) and \(\varepsilon\) denote the characteristic length and energy scales, respectively. The LJ interaction is truncated at a cutoff distance of \(r_{\mathrm c}=3.0\sigma\).

For unlike-particle pairs (A--B), we use the purely repulsive Weeks--Chandler--Andersen (WCA) potential, obtained by truncating the LJ potential at its minimum and shifting it to ensure continuity:
\begin{equation}
    \phi_{\mathrm{WCA}}(r)=
    \begin{cases}
        \phi_{\mathrm{LJ}}(r)+\varepsilon, & r<2^{1/6}\sigma,    \\
        0,                                 & r\geq2^{1/6}\sigma.
    \end{cases}
\end{equation}
The same values of \(\sigma\) and \(\varepsilon\) are used for all pair interactions.

All simulations are performed using LAMMPS~\cite{LAMMPS}. Temperature is controlled using a Nos\'e--Hoover thermostat, and the equations of motion are integrated using the velocity Verlet algorithm.

Throughout this paper, we adopt LJ reduced units, with length, energy, and mass measured in units of \(\sigma\), \(\varepsilon\), and \(m\), respectively. The corresponding units of time and temperature are \(\tau=\sigma\sqrt{m/\varepsilon}\) and \(\varepsilon/k_{\mathrm B}\), respectively. In the following MD simulations, \(\rho\) denotes the number density, whereas \(\rho_1\) and \(\rho_2\) in the preceding linear stability analysis denote mass densities.

\subsubsection{Preparation of Initial Conditions}

We use quasi-two-dimensional rectangular simulation boxes with dimensions \((L_x,L_y,L_z)=(2409,301.1,18.82)\) for \(\rho=0.6\) and \((L_x,L_y,L_z)=(2189,273.6,17.10)\) for \(\rho=0.8\), imposing periodic boundary conditions in all directions. Initially, particles of a single LJ species are placed on a face-centered cubic (FCC) lattice at a number density \(\rho\) and equilibrated at temperature \(T\) using a Nos\'e--Hoover thermostat~\cite{Hoover1985}. We use \((T,\rho)=(1.2,0.6)\) as the reference state and also perform simulations at a higher temperature \((2.4,0.6)\) and a higher density \((1.2,0.8)\) to investigate the effects of temperature and density.

\begin{figure}[htbp]
    \includegraphics[width=\linewidth]{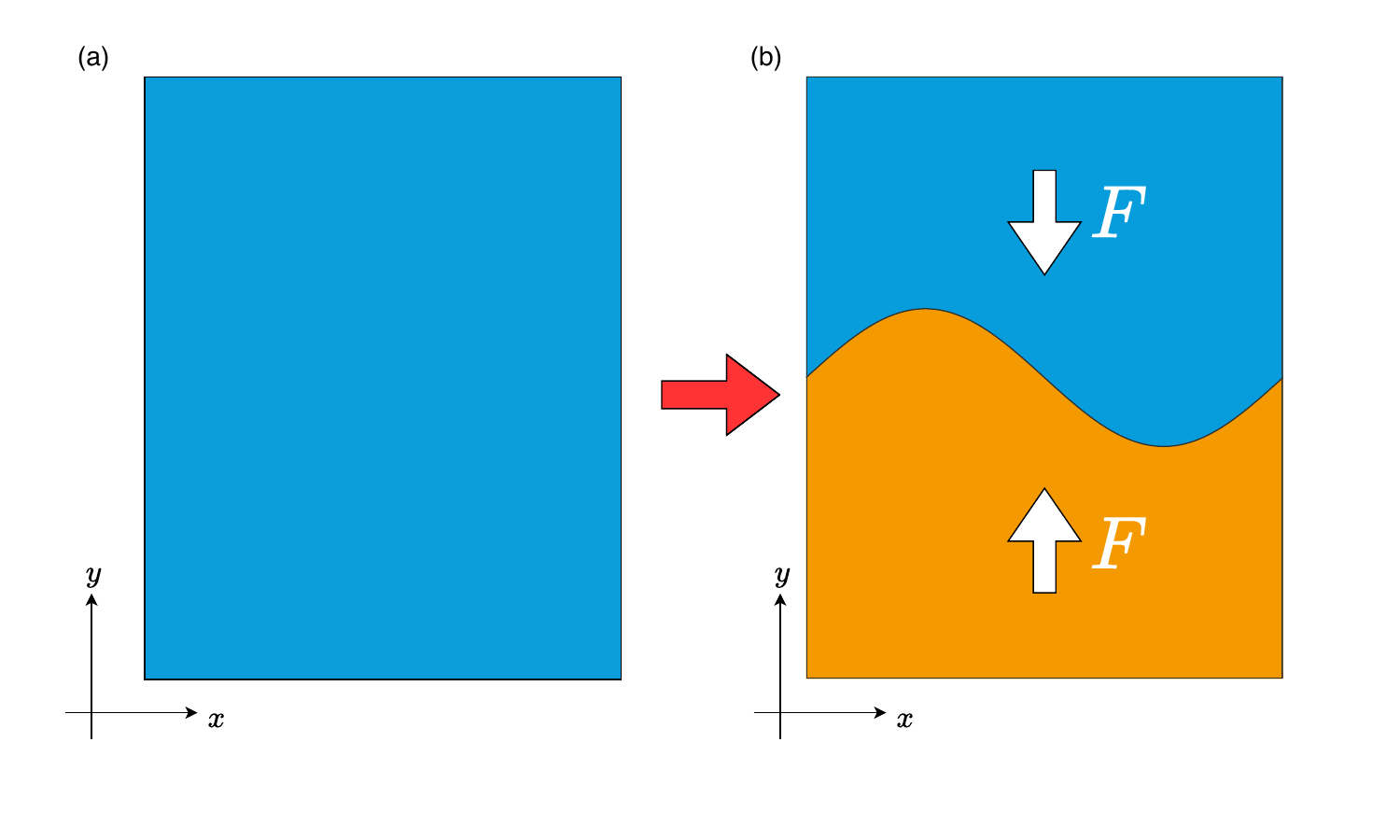}
    \caption{
        (Color online) Procedure for preparing the initial condition and directions of the applied external forces.
        (a) A fluid consisting of a single species of LJ particles is equilibrated.
        (b) Particles above and below a sinusoidal boundary are assigned to species A and B, respectively, without changing their positions or velocities.
        Subsequently, an external force of magnitude \(F\) is applied in the negative \(y\) direction to particles of species A and in the positive \(y\) direction to particles of species B.
    }
    \label{fig:initial_condition}
\end{figure}

Next, to reduce the relative influence of thermal fluctuations and accurately measure the growth rate of a prescribed mode, a sinusoidal boundary with amplitude \(A_0=5\) and wavenumber \(k\) is defined in the equilibrated single-component fluid, as shown in Fig.~\ref{fig:initial_condition}. Particles above and below this boundary are then assigned to species A and B, respectively, by changing their species labels. This procedure generates a two-phase system with a single-mode interfacial perturbation by modifying only the interparticle interactions, without changing the particle positions or velocities.

The system is then evolved by applying an external force of magnitude \(F\) downward to each particle of species A and upward to each particle of species B. By applying equal and opposite forces to the two fluids, we induce an interfacial instability corresponding to RT instability while maintaining zero net external force on the entire system. The dispersion relation is determined by varying the wavenumber \(k\) and external force \(F\) and measuring the growth rate of the interfacial perturbation under each condition. The time step is set to \(\Delta t=0.001\), with \(2.0\times10^4\) steps for equilibration followed by \(4.0\times10^5\) steps for subsequent time evolution.

\subsubsection{Measurement of Growth Rates}

The amplitude of the initially imposed mode is measured from particle configurations recorded at intervals of \(\Delta t_{\mathrm{obs}}=2\) (2000 time steps). First, the simulation domain is divided into \(M\) bins of width \(h \sim 4.69\) along the \(x\) direction, and the center-of-mass position \(f_j(t)\) in the \(y\) direction is calculated for particles of species B in each bin. Here, \(j=0,\ldots,M-1\) denotes the bin index, \(x_j\) is the center coordinate of each bin, and \(L_x=Mh\).

Assuming that the number density of particles of species B is approximately uniform within each bin and that the interface on the opposite side of the system remains flat, the displacement of the center of mass is half the interfacial displacement. Based on this relation, the interfacial displacement relative to the mean interface position is estimated as
\begin{equation}
    \eta_j(t)\simeq 2[f_j(t)-\bar{f}(t)],
    \qquad
    \bar{f}(t)=\frac{1}{M}\sum_{j=0}^{M-1}f_j(t).
\end{equation}
Subtracting the mean removes the zero-wavenumber component of the interfacial displacement.

Next, the obtained interfacial displacement is projected onto a sinusoidal function with the same wavenumber and phase as the initial perturbation, and its amplitude is calculated as
\begin{equation}
    \label{eq:DFT}
    A(t)=\frac{2}{M}\sum_{j=0}^{M-1}
    \eta_j(t)\sin(kx_j).
\end{equation}
Here, \(k=2\pi\ell/L_x\) is a wavenumber compatible with the periodic boundary conditions, and \(\ell\) is an integer satisfying \(0<\ell<M/2\). This procedure extracts the time evolution of the initially imposed mode.

In the linear regime, if the prescribed mode evolves exponentially with a single real growth rate \(n\), its amplitude is given by
\begin{equation}
    \label{eq:time_evolution_A}
    A(t)\simeq C\exp(nt),
\end{equation}
where \(C\) is a constant amplitude prefactor. Denoting the initial perturbation amplitude by \(A_0\), we obtain, for \(A(t)>0\),
\begin{equation}
    \ln\left(\frac{A(t)}{A_0}\right)
    \simeq \ln\left(\frac{C}{A_0}\right)+nt.
\end{equation}
The growth rate \(n\) is therefore determined by a linear fit to the time dependence of \(\ln[A(t)/A_0]\). Positive values of \(n\) indicate the growth of unstable modes, whereas negative values indicate the decay of stable modes.

For fitting, we select a time interval in which the effects of initial transients and nonlinearities are small and the amplitude of the prescribed mode remains sufficiently larger than thermal fluctuations. In particular, for stable modes, the accuracy of the growth rate measurement decreases as the amplitude decays to a level comparable to thermal fluctuations, making the selection of the fitting interval particularly important.

\section{Results}
\label{sec:results}

\subsection{Observation of Growing and Decaying Modes}

\begin{figure}[htbp]
    \centering
    \makebox[\columnwidth][l]{(a)}\par\smallskip
    \begin{minipage}[b]{0.24\columnwidth}
        \centering
        $t=0$\par\smallskip
        \includegraphics[width=0.9\columnwidth]{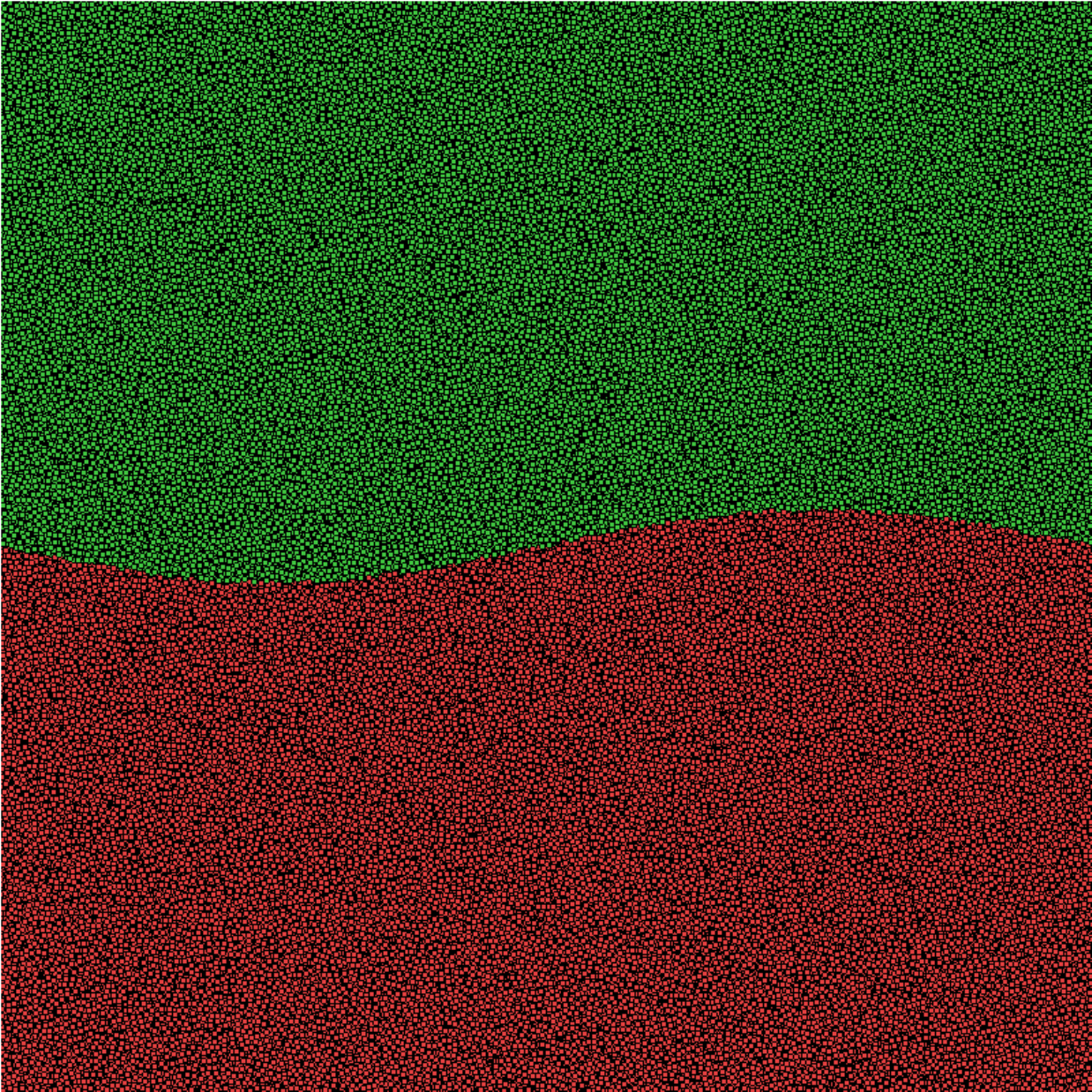}
    \end{minipage}
    \begin{minipage}[b]{0.24\columnwidth}
        \centering
        $t=300$\par\smallskip
        \includegraphics[width=0.9\columnwidth]{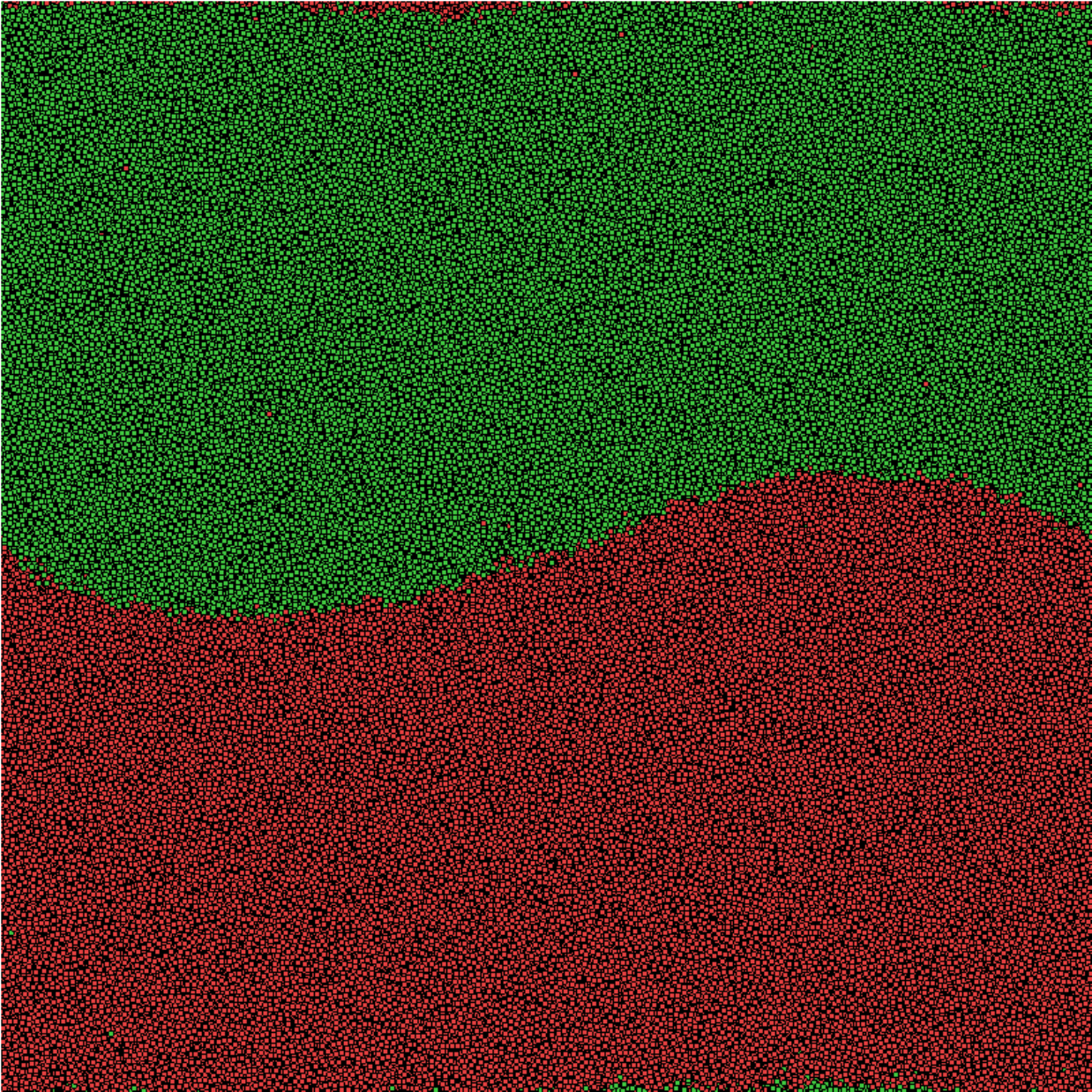}
    \end{minipage}
    \begin{minipage}[b]{0.24\columnwidth}
        \centering
        $t=600$\par\smallskip
        \includegraphics[width=0.9\columnwidth]{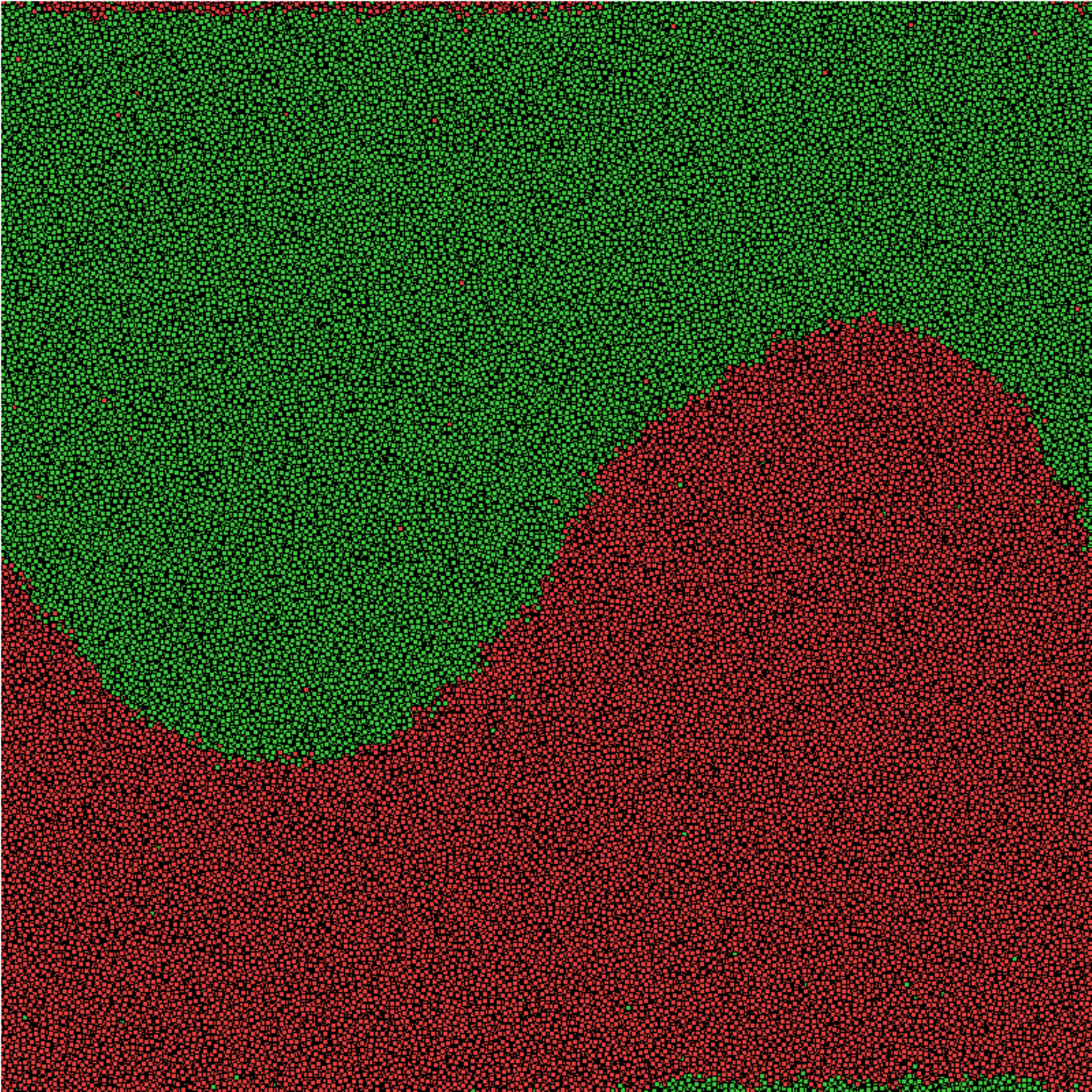}
    \end{minipage}
    \begin{minipage}[b]{0.24\columnwidth}
        \centering
        $t=900$\par\smallskip
        \includegraphics[width=0.9\columnwidth]{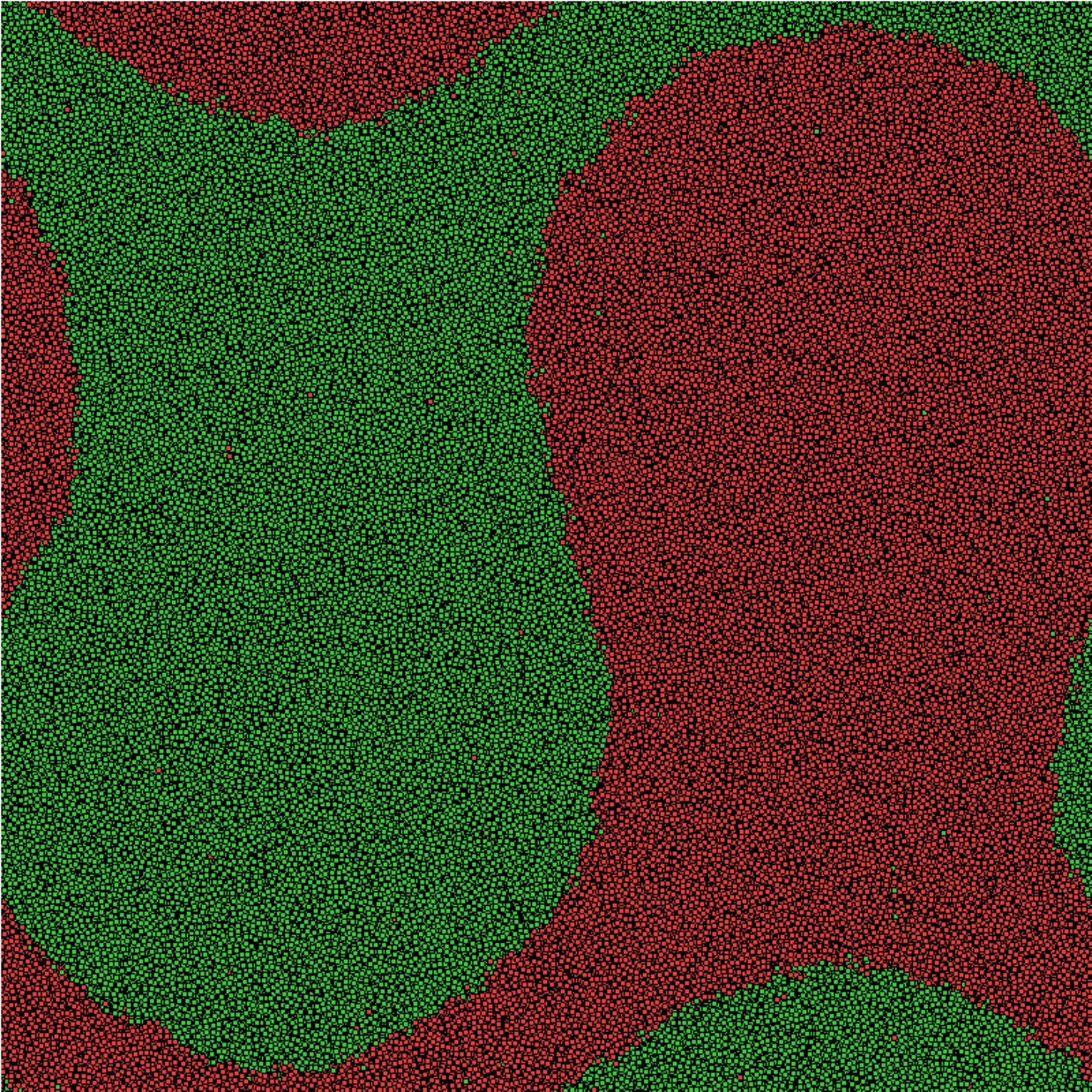}
    \end{minipage}

    \par\vspace{2em}
    \makebox[\columnwidth][l]{(b)}\par\smallskip

    \begin{minipage}[b]{0.24\columnwidth}
        \centering
        $t=0$\par\smallskip
        \includegraphics[width=0.9\columnwidth]{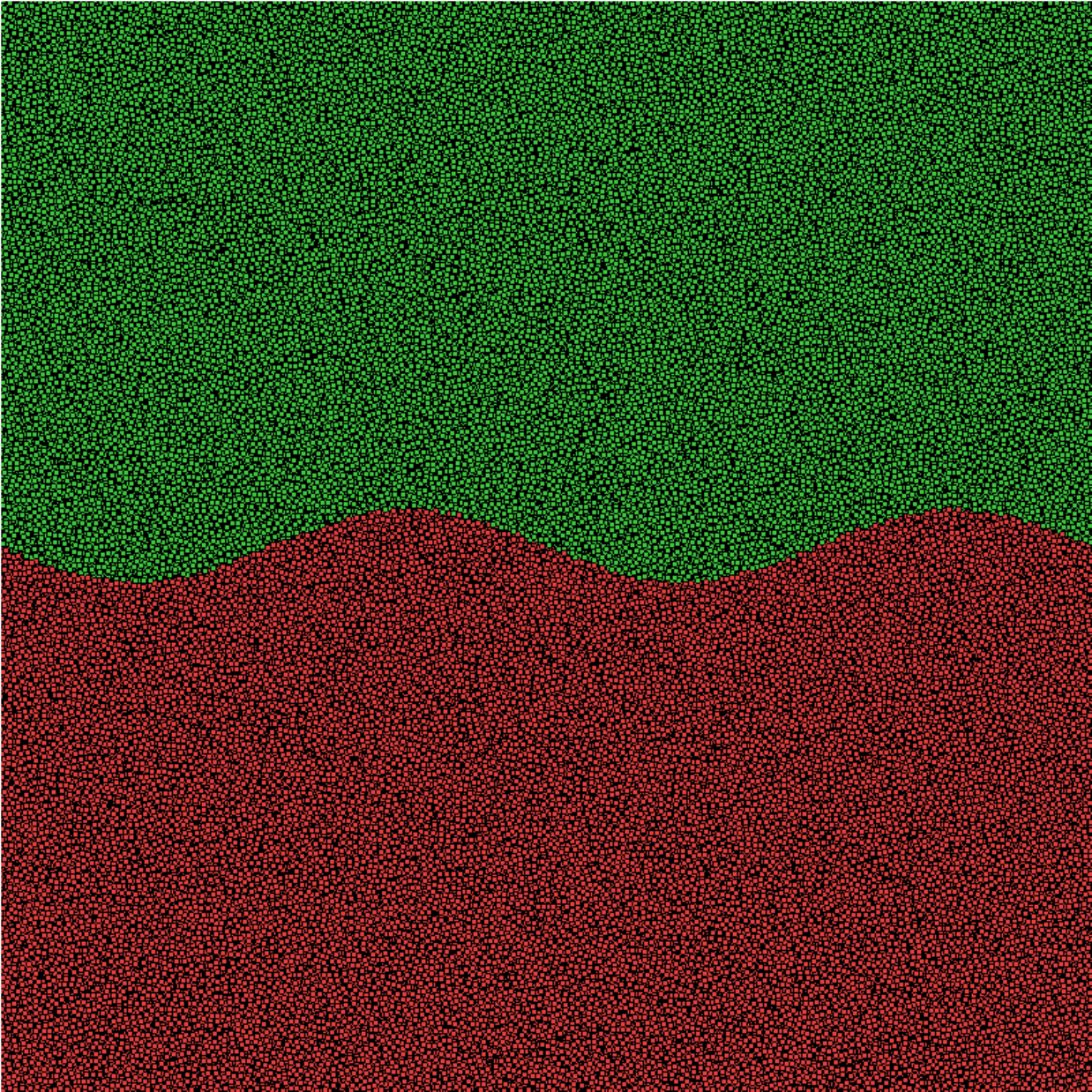}
    \end{minipage}
    \begin{minipage}[b]{0.24\columnwidth}
        \centering
        $t=100$\par\smallskip
        \includegraphics[width=0.9\columnwidth]{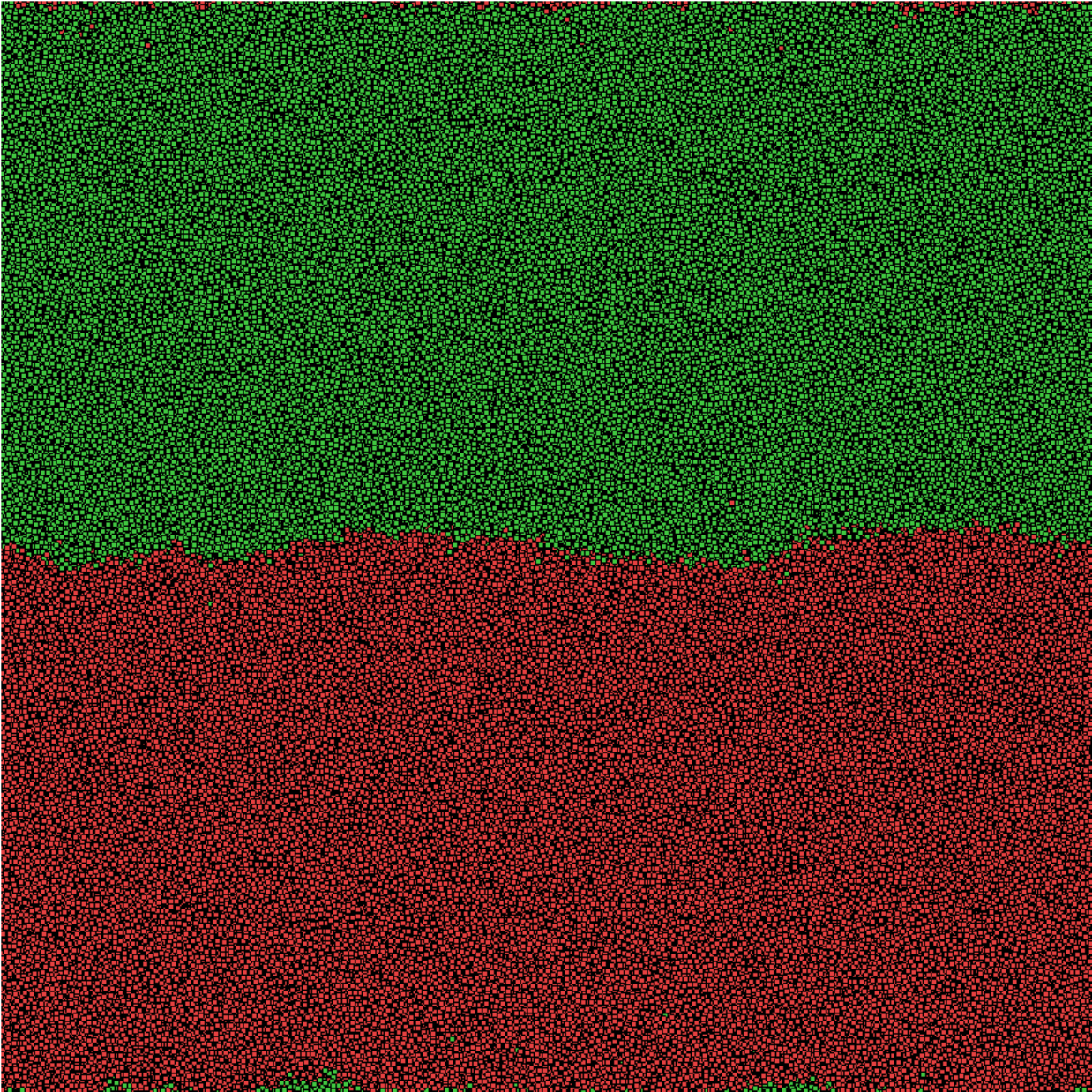}
    \end{minipage}
    \begin{minipage}[b]{0.24\columnwidth}
        \centering
        $t=200$\par\smallskip
        \includegraphics[width=0.9\columnwidth]{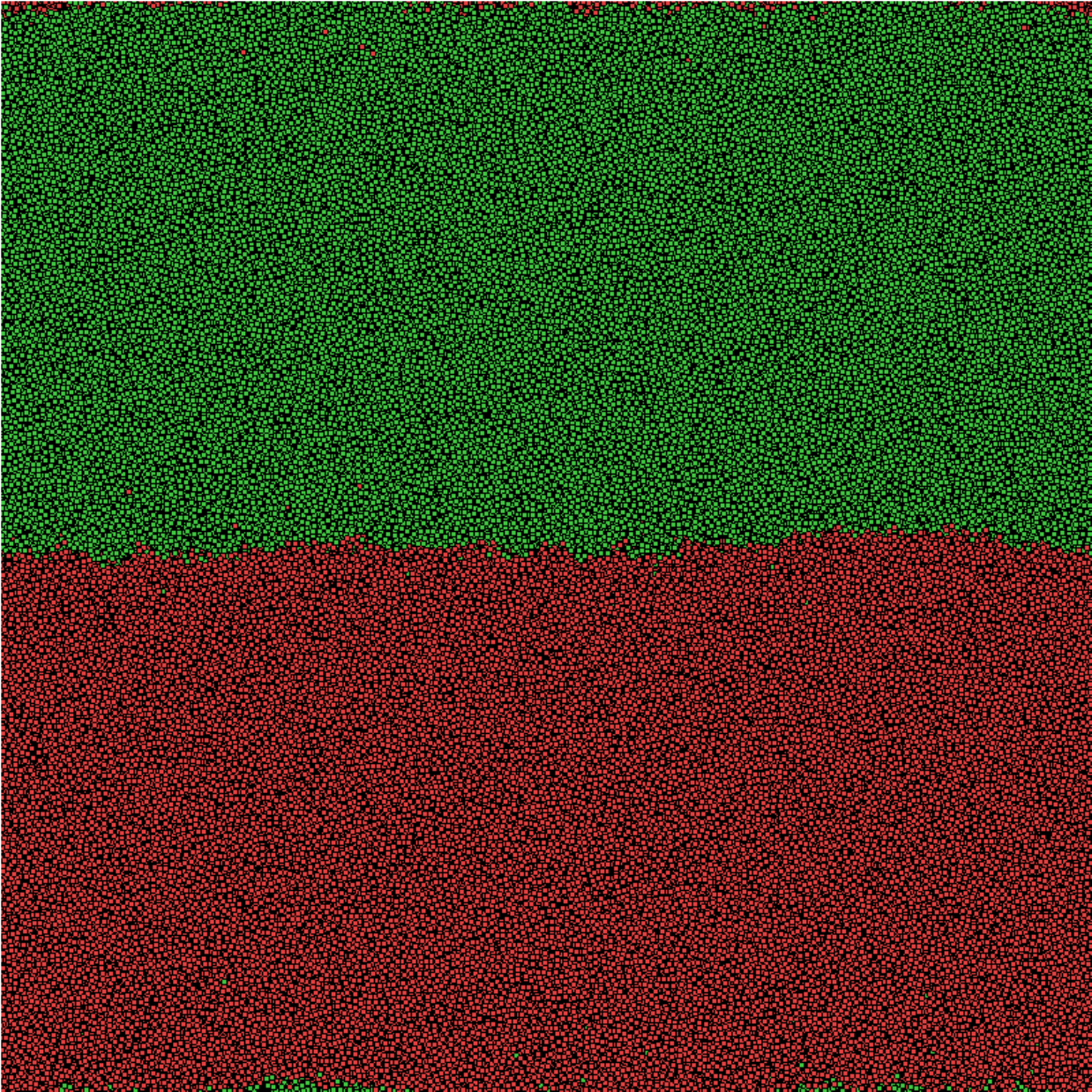}
    \end{minipage}
    \begin{minipage}[b]{0.24\columnwidth}
        \centering
        $t=300$\par\smallskip
        \includegraphics[width=0.9\columnwidth]{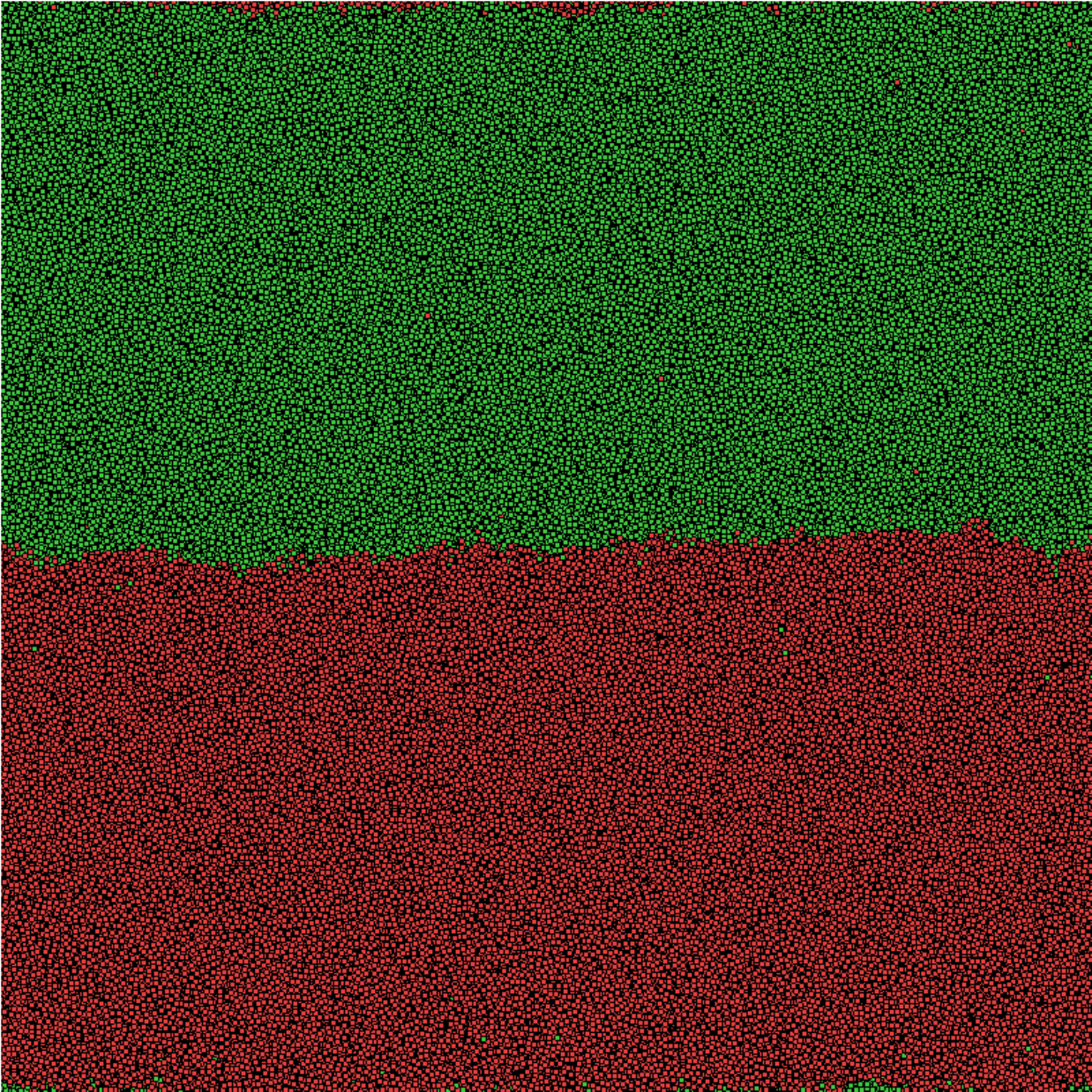}
    \end{minipage}

    \caption{
        (Color online) Snapshots of the time evolution of the interface during RT instability.
        (a) Unstable mode (\(k=0.0417\)): The initial perturbation grows with time.
        (b) Stable mode (\(k=0.0835\)): The initial perturbation decays, and the interface becomes nearly flat.
        The external force is \(F=0.002\) in both cases.
        A smaller system with dimensions \((L_x,L_y,L_z)=(150.6,150.6,18.82)\) is shown for clarity.
    }

    \label{fig:snapshots}
\end{figure}

By imposing a single-mode perturbation on the initial interface, we observe the growth of unstable modes and the decay of stable modes. Figure~\ref{fig:snapshots} shows representative snapshots of both cases. To illustrate the time evolution of the interface, we use a smaller system with dimensions \((L_x,L_y,L_z)=(150.6,150.6,18.82)\). For an external force of \(F=0.002\), the initial perturbation grows with time at a wavenumber of \(k=2\pi/L_x\simeq0.0417\), leading to increasingly pronounced interfacial deformation (Fig.~\ref{fig:snapshots}(a)). In contrast, at \(k=4\pi/L_x\simeq0.0835\), the initial perturbation decays, and the interface relaxes to a nearly flat state (Fig.~\ref{fig:snapshots}(b)). Thus, both growth and decay of interfacial perturbations are observed depending on the wavenumber, even under the same external force.

\begin{figure}[htbp]
    \makebox[\columnwidth][l]{(a)}\par\smallskip
    \includegraphics[width=9cm]{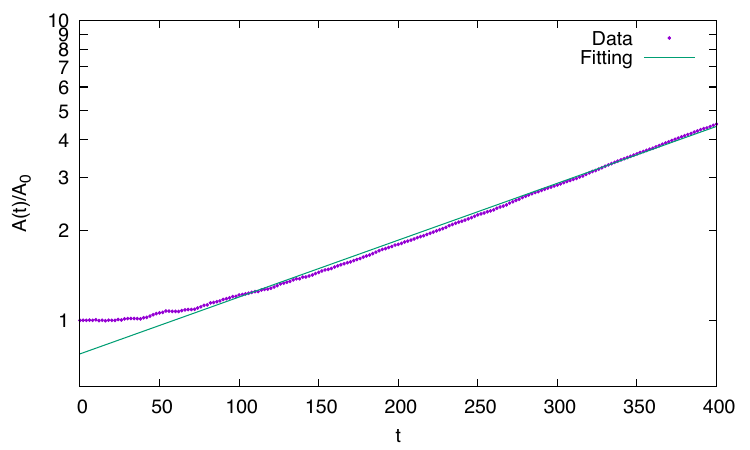}
    \makebox[\columnwidth][l]{(b)}\par\smallskip
    \includegraphics[width=9cm]{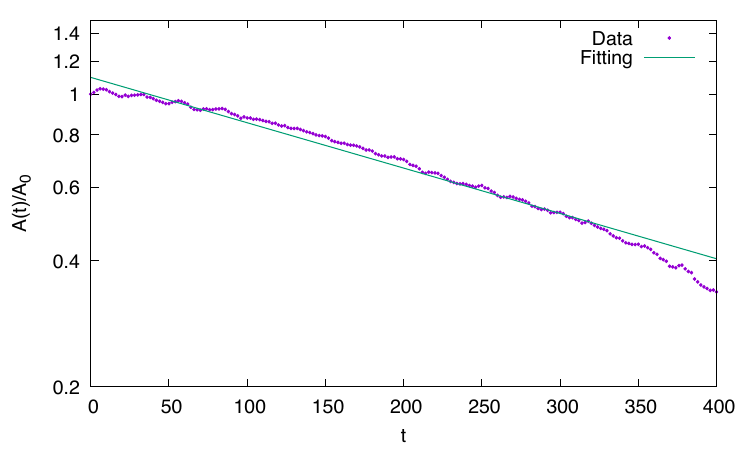}
    \caption{
        Time evolution of the amplitude \(A(t)/A_0\) of the interfacial perturbation at the prescribed wavenumber.
        (a) Unstable mode (\(k=0.0313\)).
        (b) Stable mode (\(k=0.0678\)).
        The vertical axis is shown on a base-10 logarithmic scale.
        Symbols represent the MD simulation results, and solid lines show fits to \(A(t)=C\exp(nt)\).
    }
    \label{fig:time_evolution}
\end{figure}

Next, Fig.~\ref{fig:time_evolution} shows the time evolution of the amplitude \(A(t)\) obtained from the Fourier component at the prescribed wavenumber. Figures~\ref{fig:time_evolution}(a) and \ref{fig:time_evolution}(b) correspond to an unstable mode with \(k=0.0313\) and a stable mode with \(k=0.0678\), respectively. The amplitude increases with time for the unstable mode, whereas it decreases for the stable mode. In both cases, the time evolution of the amplitude is well described by a single exponential function, \(A(t)\propto\exp(nt)\), over an appropriate time interval, allowing positive and negative growth rates to be determined, respectively. In particular, the decay rate of the stable mode can be evaluated by restricting the fitting interval to times before the amplitude becomes comparable to thermal fluctuations.

These results demonstrate that specifying the wavenumber of the initial perturbation enables the time evolution of individual modes to be measured, including stable modes whose signals are easily obscured by thermal fluctuations.

\subsection{Dispersion Relation and Transport Coefficients}

\begin{figure}[htbp]
    \includegraphics[width=9cm]{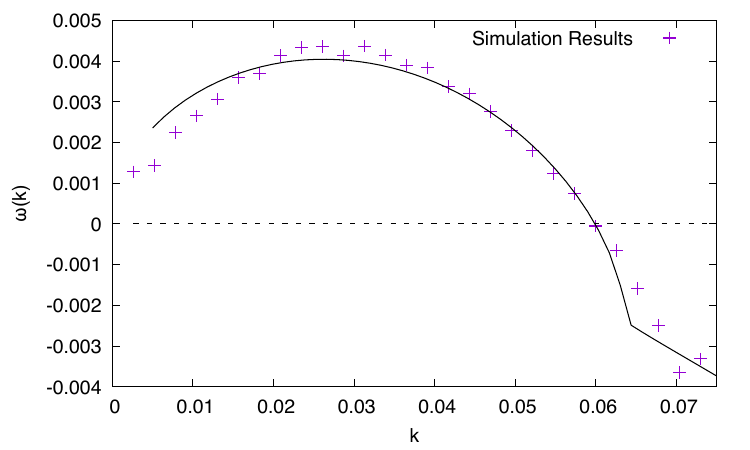}
    \includegraphics[width=9cm]{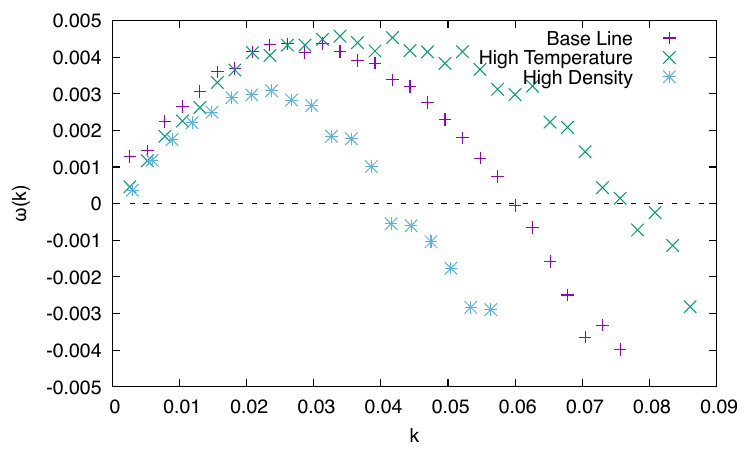}
    \caption{
        (Color online) Dispersion relations of RT instability.
        (a) Wavenumber dependence of the growth rate \(n\) for the reference state \((T,\rho)=(1.2,0.6)\). Symbols represent the MD simulation results, and solid lines show theoretical curves based on Eq.~\eqref{eq:simulation-dispersion}.
        (b) Comparison of the reference state, the higher-temperature state \((T,\rho)=(2.4,0.6)\), and the higher-density state \((T,\rho)=(1.2,0.8)\).
    }
    \label{fig:dispersion}
\end{figure}

Figure~\ref{fig:dispersion}(a) shows the wavenumber dependence of the growth rate \(n\) for the reference state \((T,\rho)=(1.2,0.6)\). Symbols represent the results obtained from MD simulations, while the solid line shows the theoretical curve based on Eq.~\eqref{eq:simulation-dispersion}. Here, the interfacial tension \(\gamma\) and dynamic viscosity \(\mu\) are estimated from the critical wavenumber \(k_c\) and the slope \(s=(dn/dk)_{k_c}\) of the measured dispersion relation near \(k_c\). The measured growth rates are well described by the dispersion relation predicted by linear stability theory, including not only unstable modes but also stable modes with \(n<0\). In particular, accurate measurements of the decay rates of stable modes enable the transport coefficients to be estimated using data from both sides of the critical wavenumber.

Figure~\ref{fig:dispersion}(b) shows the dispersion relations for the reference state, a higher-temperature state at fixed number density \((T=2.4,\rho=0.6)\), and a higher-density state at fixed temperature \((T=1.2,\rho=0.8)\). The decay rates of stable modes can also be accurately measured under these conditions, allowing the critical wavenumber and the slope of the dispersion relation near it to be determined for each state. These measurements enable us to estimate the interfacial tension and dynamic viscosity from the dispersion relations and examine their temperature and density dependence.

Next, we compare the interfacial tension \(\gamma\) and dynamic viscosity \(\mu\) inferred from the dispersion relation of RT instability with values independently measured in equilibrium simulations. The methods used to determine these properties under equilibrium conditions are described in Appendix~\ref{sec:equilibrium-transport}. Table~\ref{tb:comparison} presents the comparison for the reference, higher-temperature, and higher-density states. The inferred interfacial tensions differ from their equilibrium values by approximately 10--36\%, with the direction of the difference depending on the conditions. In contrast, the inferred dynamic viscosities exceed their equilibrium counterparts under all conditions, with differences ranging from approximately 22\% to 57\%. These results indicate that, even when the dispersion relation of RT instability is well described by continuum theory, the material properties inferred from it do not necessarily agree with their equilibrium counterparts.


\begin{table}[htbp]
    \centering
    \begin{tabular}{cc|cc|cc}
        \hline
        $T$ & $\rho$ & $\gamma$        & $\gamma$         & $\mu$           & $\mu$           \\
            &        & Equilibrium     & RT instability   & Equilibrium     & RT instability  \\
        \hline
        1.2 & 0.6    & 0.80 $\pm$ 0.03 & 0.67 $\pm$ 0.005 & 0.76 $\pm$ 0.06 & 1.27 $\pm$ 0.05 \\
        2.4 & 0.6    & 0.56 $\pm$ 0.04 & 0.42 $\pm$ 0.01  & 0.96 $\pm$ 0.04 & 1.00 $\pm$ 0.13 \\
        1.2 & 0.8    & 2.27 $\pm$ 0.04 & 1.88 $\pm$ 0.03  & 1.91 $\pm$ 0.07 & 3.52 $\pm$ 0.27 \\
        \hline
    \end{tabular}
    \caption{
        Comparison of the interfacial tension \(\gamma\) and dynamic viscosity \(\mu\) obtained from equilibrium simulations and inferred from the dispersion relations of RT instability.
        Here, \(T\) denotes the temperature and \(\rho\) the number density.
    }
    \label{tb:comparison}
\end{table}

\section{Discussion and Summary}
\label{sec:summary}

In this study, we investigated the effects of thermal fluctuations and atomic discreteness on deviations from continuum theory observed at microscopic scales by measuring the dispersion relation of Rayleigh--Taylor (RT) instability at a liquid--liquid interface using molecular dynamics (MD) simulations. By imposing a single-mode perturbation on the initial interface with an amplitude sufficiently larger than thermal fluctuations, we accurately measured not only the growth of unstable modes but also the decay of stable modes. Although this approach requires a separate simulation for each wavenumber, it enables the dispersion relation to be determined over a wide range of wavenumbers, including the stable regime, where accurate measurements have been difficult with conventional methods.

In conventional approaches based on spontaneously arising fluctuations at an initially flat interface, the small amplitudes of individual modes limit the accuracy of growth rate measurements due to the influence of thermal fluctuations. In particular, stable modes are easily obscured by thermal fluctuations, making accurate measurements difficult. In this study, by selectively imposing an initial perturbation to reduce the relative influence of thermal fluctuations, we found that the measured dispersion relation, including the stable regime, is well described by the functional form predicted by linear stability theory. These results suggest that thermal fluctuations play an important role in the deviations from theoretical predictions observed at microscopic scales and that atomic discreteness alone does not necessarily imply a breakdown of continuum theory.

On the other hand, comparison of the interfacial tension and dynamic viscosity inferred from the critical wavenumber and the slope of the dispersion relation near it with values independently measured in equilibrium simulations revealed substantial discrepancies.For interfacial tension, the values inferred from the dispersion relation are lower than the equilibrium values under all conditions. As for the viscosity coefficient, the estimated values show good agreement with the equilibrium values under high-temperature conditions, but significantly exceed them under other conditions. Here, the viscosity obtained from equilibrium simulations is a bulk property measured in a homogeneous fluid without an interface. In contrast, the interfacial dynamics of RT instability may also be influenced by the local viscous properties near the interface. Indeed, a previous study reported that the local viscosity near the interface between two Lennard--Jones fluids can be lower than the bulk viscosity~\cite{Galliero2010}. If such a reduction in viscosity near the interface were dominant, the effective viscosity inferred from RT instability would be expected to be lower than the bulk value. However, our results show the opposite trend, with the inferred viscosity exceeding the equilibrium bulk value under all conditions studied. This finding indicates that a reduction in viscosity near the interface alone cannot explain the observed discrepancies.

Future work should evaluate systematic errors in the estimated material properties by varying the initial perturbation amplitude, fitting interval, and wavenumber resolution near the critical wavenumber. It is also important to examine finite-size effects and the influence of periodic boundary conditions by varying the system size and the separation between interfaces. Furthermore, at shorter wavelengths, the effects of atomic discreteness are expected to become more pronounced as the perturbation wavelength approaches the interatomic spacing. Extending the analysis to higher wavenumbers would therefore help clarify the limits of applicability of the continuum approximation. In addition to these investigations, directly evaluating the local viscous properties near the interface is essential for understanding the discrepancies between the material properties inferred from the dispersion relation of RT instability and those measured under equilibrium conditions.

\begin{acknowledgments}
    The authors thank H. Noguchi and H. Nakano for fruitful discussions.
    This work was supported by JSPS KAKENHI Grant Nos. JP21K11923 and JP26K06949.
    Computational resources were provided in part by the Supercomputer Center, Institute for Solid State Physics, The University of Tokyo.
\end{acknowledgments}

\bibliography{reference}

\appendix

\section{Definition of the Effective Atwood Number}
\label{sec:effective-atwood}

In this section, we derive the effective Atwood number for the simulation setup used in this study. In conventional RT instability, the Atwood number \(A_t\) is defined in terms of the mass densities of the upper and lower fluids, \(\rho_1\) and \(\rho_2\), respectively, as
\[
    A_t=\frac{\rho_1-\rho_2}{\rho_1+\rho_2}.
\]
For a common downward gravitational acceleration \(g>0\), the driving acceleration in linear stability theory is given by \(gA_t\).

In the present study, the upper fluid (species A) and the lower fluid (species B) have the same particle mass \(m\) and number density \(\rho\). Therefore, the Atwood number defined in terms of the mass densities is zero. However, an external force of magnitude \(F>0\) is applied downward to each particle of species A and upward to each particle of species B, providing the driving force for RT instability. Taking the downward direction as positive, we consider a reference frame accelerating upward with acceleration \(a\) relative to the simulation box. In this accelerating frame, the apparent forces \(f_A\) and \(f_B\) acting on particles of species A and B, respectively, are given by
\[
    \begin{aligned}
        f_A & = ma+F, \\
        f_B & = ma-F.
    \end{aligned}
\]
Here, \(a\) is chosen such that \(f_A>f_B>0\).

We now interpret these forces as arising from a common downward gravitational acceleration \(g\), with the difference in forces attributed to apparent particle masses \(m_A\) and \(m_B\). This gives
\[
    \begin{aligned}
        m_A g & = ma+F, \\
        m_B g & = ma-F.
    \end{aligned}
\]
Since particles of species A and B have the same number density \(\rho\), the corresponding apparent mass densities \(\rho_A\) and \(\rho_B\) are given by
\[
    \begin{aligned}
        \rho_A & = \rho m_A, \\
        \rho_B & = \rho m_B.
    \end{aligned}
\]
The effective Atwood number \(\tilde{A}_t\) for this system can therefore be defined as
\[
    \tilde{A}_t
    \equiv \frac{\rho_A-\rho_B}{\rho_A+\rho_B}
    =\frac{F}{ma}.
\]
Thus, for a fixed acceleration \(a\), the effective Atwood number is proportional to the applied force \(F\).

Choosing the acceleration of the reference frame to be equal to the reference gravitational acceleration, \(a=g\), yields
\begin{equation}
    g\tilde{A}_t=\frac{F}{m}.
\end{equation}
Therefore, the driving acceleration \(F/m\) due to the external forces can be identified with the gravitational driving acceleration \(gA_t\) in conventional RT instability. This correspondence is analogous to the Boussinesq approximation, in which density differences are retained only in the buoyancy term, while a common density is used in the inertial terms~\cite{Mikaelian2014}. In conventional RT instability involving fluids of different densities, asymmetry arises from the density difference between the upper and lower fluids. In contrast, such asymmetry is absent in the present simulations because the two fluids have equal mass densities. In conventional gravitational systems, the Boussinesq approximation, which neglects this asymmetry, is justified when the Atwood number is sufficiently small.

\section{Measurement of Interfacial Tension and Viscosity under Equilibrium Conditions}
\label{sec:equilibrium-transport}

To compare with the material properties inferred from the dispersion relation of RT instability, we independently measured the interfacial tension \(\gamma\) and dynamic viscosity \(\mu\) using equilibrium MD simulations. The temperature \(T\), number density \(\rho\), particle mass \(m\), and interparticle interactions were identical to those used in the RT instability simulations, but no external forces were applied. We used rectangular simulation boxes with periodic boundary conditions in all directions, containing \(N=10^6\) particles. The box dimensions were \((L_x,L_y,L_z)=(188,94.1,94.1)\) for \(\rho=0.6\) and \((L_x,L_y,L_z)=(170,85.5,85.5)\) for \(\rho=0.8\).

\subsection{Interfacial Tension}

Particles of species A and B were initially placed in opposite halves of the simulation box along the \(x\) direction and equilibrated at temperature \(T\). With the interface normal along the \(x\) direction, the interfacial tension was calculated from the difference between the normal and tangential components of the pressure tensor. Since two interfaces are present due to the periodic boundary conditions, the interfacial tension per interface is given by
\begin{equation}
    \gamma=\frac{1}{2}\int_0^{L_x}
    \left[\langle P_{xx}(x)\rangle-
        \frac{\langle P_{yy}(x)\rangle+\langle P_{zz}(x)\rangle}{2}\right]\,dx,
    \label{eq:equilibrium-gamma}
\end{equation}
where \(P_{\alpha\beta}(x)\) is the local pressure tensor averaged over the \(yz\) plane parallel to the interface, and \(\langle\cdot\rangle\) denotes a time average in equilibrium.

The simulation box was divided into 1000 bins along the \(x\) direction, and the pressure tensor was measured in each bin. The time step was set to \(\Delta t=0.001\), and measurements were performed over \(4.0\times10^4\) steps following \(2.0\times10^4\) equilibration steps. The mean interfacial tension and its standard deviation were obtained from five independent runs.

\subsection{Viscosity}

The bulk dynamic viscosity \(\mu\) of each fluid was determined from equilibrium simulations of a homogeneous bulk system consisting only of species A particles by integrating the shear-stress autocorrelation function using the Green--Kubo relation:
\begin{equation}
    \mu=\frac{V}{k_{\mathrm B}T}\int_0^\infty
    \left\langle\delta P_{xy}(t)\delta P_{xy}(0)\right\rangle\,dt,
    \qquad
    \delta P_{xy}=P_{xy}-\langle P_{xy}\rangle,
    \label{eq:green-kubo-viscosity}
\end{equation}
where \(V\) is the volume of the bulk system and \(k_{\mathrm B}\) is the Boltzmann constant, which is unity in the reduced units used in this study. Here, \(P_{xy}\) is an off-diagonal component of the pressure tensor normalized by the system volume, and \(\langle\cdot\rangle\) denotes an equilibrium average. In an isotropic bulk fluid, the three off-diagonal components \(xy\), \(xz\), and \(yz\) are statistically equivalent. Therefore, the viscosities obtained from these components were averaged. The kinematic viscosity \(\nu\) used in the main text is related to the dynamic viscosity by \(\nu=\mu/(m\rho)\), where \(m\rho\) is the mass density.

For the viscosity measurements, the integration time step was set to \(\Delta t=0.005\). Following equilibration for a duration of 500, measurements were performed over a duration of 1500. Temperature was controlled using a Langevin thermostat~\cite{Brunger1984}. The three off-diagonal components of the pressure tensor were sampled at time intervals of 0.025, and their respective autocorrelation functions were calculated. The autocorrelation functions were evaluated up to the maximum correlation time and cumulatively averaged over the entire measurement period, with updates every 10 time units. The resulting autocorrelation functions were integrated using the trapezoidal rule to obtain the viscosity from each component, and the average of the three values was taken as the final estimate. The mean viscosity and its standard deviation were determined from five independent runs.

\section{Derivation of Viscosity from the Dispersion Relation Near the Critical Wavenumber}
\label{sec:critical-slope}

We consider the same system of two semi-infinite layers of incompressible Newtonian fluids as in the main text. The mass densities of the upper and lower fluids are denoted by \(\rho_1\) and \(\rho_2\), respectively, with \(\rho_1>\rho_2\), \(\gamma>0\), and \(\nu_i>0\). We also define \(P\equiv\rho_1+\rho_2\). Denoting the left-hand side of Eq.~\eqref{eq:dispersion} by \(\mathcal{D}(k,n)\), the dispersion relation can be written as \(\mathcal{D}(k,n)=0\). In the following, we expand this dispersion relation near the critical wavenumber \(k_c\) to derive a relation that allows the viscosity to be determined from its slope.

We consider the limit \(n\to0\) at fixed \(k>0\) near the critical wavenumber \(k_c>0\). Choosing the branch of the square root for which \(q_i\to k\) as \(n\to0\), we obtain the expansion
\begin{equation}
    \label{eq:q-expansion}
    q_i
    =k+\frac{n}{2\nu_i k}
    -\frac{n^2}{8\nu_i^2 k^3}
    +O(n^3),
\end{equation}
provided that \(\left|n/(\nu_i k^2)\right|\ll1\).
Substituting this expansion into Eq.~\eqref{eq:dispersion}, multiplying by \(n\), and collecting terms yields
\begin{equation}
    \label{eq:critical_expansion}
    n\mathcal{D}(k,n)
    =C_0(k)+C_1(k)n+O(n^2).
\end{equation}

where
\begin{equation}
    \label{eq:critical_C0}
    C_0(k)
    =-\frac{g}{2P}
    \left[
        \frac{k^2\gamma}{gP}
        -\frac{\rho_1-\rho_2}{P}
        \right]
    \left(
    \frac{\rho_1}{\nu_2}
    +\frac{\rho_2}{\nu_1}
    \right)
\end{equation}
and
\begin{equation}
    \label{eq:critical_C1}
    \begin{aligned}
        C_1(k)
         & =\frac{g}{8Pk^2}
        \left[
            \frac{k^2\gamma}{gP}
            -\frac{\rho_1-\rho_2}{P}
            \right]
        \left(
        \frac{\rho_1}{\nu_2^2}
        +\frac{\rho_2}{\nu_1^2}
        \right)                                          \\
         & \quad-\frac{4k\rho_1\rho_2}{P^2}              \\
         & \quad+\frac{2k(\rho_2\nu_2-\rho_1\nu_1)}{P^2}
        \left(
        \frac{\rho_1}{\nu_2}
        -\frac{\rho_2}{\nu_1}
        \right)                                          \\
         & \quad+\frac{k(\rho_2\nu_2-\rho_1\nu_1)^2}
        {P^2\nu_1\nu_2}.
    \end{aligned}
\end{equation}

At the critical wavenumber
\begin{equation}
    \label{eq:appendix_kc}
    k_c=\sqrt{\frac{(\rho_1-\rho_2)g}{\gamma}},
\end{equation}
we have \(C_0(k_c)=0\).
From Eqs.~\eqref{eq:critical_C0} and \eqref{eq:critical_C1}, we obtain
\begin{align}
    C_0'(k_c)
     & =-\frac{\gamma k_c}{P^2}
    \left(
    \frac{\rho_1}{\nu_2}
    +\frac{\rho_2}{\nu_1}
    \right),                    \\
    C_1(k_c)
     & =-\frac{k_c}{P^2}
    \frac{(\rho_1\nu_1+\rho_2\nu_2)^2}
    {\nu_1\nu_2}.
\end{align}

Let \(k=k_c+\delta k\), and consider the solution branch passing through \(n=0\) at \(k=k_c\), with \(|\delta k|\ll k_c\). Since \(C_1(k_c)\ne0\), we have \(n=O(\delta k)\), and Eq.~\eqref{eq:critical_expansion} can be expanded as
\begin{equation}
    C_0'(k_c)\delta k+C_1(k_c)n
    +O(\delta k^2)=0.
\end{equation}

Therefore, we obtain
\begin{equation}
    \label{eq:general_critical_slope}
    n=
    -\frac{\gamma}{\rho_1\nu_1+\rho_2\nu_2}
    (k-k_c)
    +O((k-k_c)^2).
\end{equation}
When the two fluids have equal kinematic viscosities, \(\nu_1=\nu_2=\nu\), this expression reduces to Eq.~\eqref{eq:critical-slope} in the main text.

For the equal-density system driven by oppositely directed external forces considered in this study, we replace the gravitational driving acceleration \(g(\rho_1-\rho_2)/P\) with \(F/m\) and set the mass densities of the two fluids to \(\rho_1=\rho_2=m\rho\). Under this correspondence, the critical wavenumber becomes
\begin{equation}
    k_c=\sqrt{\frac{2\rho F}{\gamma}}.
\end{equation}
Furthermore, assuming equal kinematic viscosities \(\nu\) for the two fluids and using the dynamic viscosity \(\mu=m\rho\nu\) of each fluid, we obtain
\begin{equation}
    \left.\frac{dn}{dk}\right|_{k_c}
    =-\frac{\gamma}{2\mu}.
\end{equation}
Thus, the interfacial tension \(\gamma\) can be determined from the critical wavenumber \(k_c\) of the RT dispersion relation, while its slope \(s\) near the critical wavenumber gives the ratio \(\gamma/\mu=-2s\). Combining these relations allows the dynamic viscosity \(\mu\) to be determined as well. In this study, we used this approach to estimate the interfacial tension and dynamic viscosity from the dispersion relation obtained from nonequilibrium interfacial dynamics and compared these estimates with values independently measured under equilibrium conditions.

\end{document}